\documentclass[journal,comsoc]{IEEEtran}

\usepackage{amsmath}
\usepackage{amsthm}
\usepackage{amsfonts}
\usepackage{amssymb}
\usepackage{cite}
\usepackage{graphicx}
\usepackage{booktabs}
\usepackage{xurl}

\newtheorem{remark}{Remark}

\title{Orbit-Aware Spatial Modeling for Satellite Networks: From Points to Orbits}

\author{Chang-Sik~Choi,~\IEEEmembership{Member, IEEE}
	\IEEEcompsocitemizethanks{\IEEEcompsocthanksitem{Chang-Sik Choi is an Assistant Professor at School of EE, KAIST. email: changsik@kaist.ac.kr}}
}
\begin{document}

	\maketitle
\begin{abstract}
Low Earth orbit (LEO) and medium Earth orbit (MEO) satellite networks are shaped by orbital mechanics, yet many stochastic geometry models place satellites as spatially independent points on a sphere. Such models are useful for aggregate quantities. However, they remove the orbital-plane structure needed to distinguish handover types and to represent inter-satellite routing. We organize two complementary abstractions. A Cox model represents random orbital support in heterogeneous or incompletely known deployments. A Walker model preserves the plane spacing and satellite phasing of an engineered constellation. We formalize their hybrid superposition through a Walker satellite fraction that spans the Cox and Walker endpoints. The resulting framework retains the aggregate quantities available from spatially independent models while adding the orbital identity needed for orbit-dependent analysis. Comparisons with matched Poisson and binomial baselines and a propagated Starlink--OneWeb superposition show that orbital support can materially affect even an aggregate metric, whereas intra-orbit and inter-orbit events cannot be distinguished after that support is removed. The preserved orbital structure also enables routing analysis and, for designed constellations, long-term evaluation through representative phase states. Together, these results show that model detail should be selected according to the information required by the metric. Spatially independent models remain useful when instantaneous locations are sufficient, whereas Cox, Walker, or hybrid models become necessary when orbital support, orbital identity, or temporal evolution is part of the question.
\end{abstract}

\section{Introduction}
\IEEEPARstart{S}{atellite} communication networks have recently gained significant attention due to the rapid deployment of large-scale low Earth orbit (LEO) and medium Earth orbit (MEO) constellations~\cite{FCCStarlink,FCCOneWeb,FCCKuiper}. These systems are expected to provide global coverage and support a wide range of applications, including broadband connectivity, positioning, and remote sensing. As a result, there has been growing interest in developing tractable analytical models to evaluate their performance.

Stochastic geometry has become a tractable way to obtain first-order design insight for large wireless systems~\cite{baccelli2010stochastic}. In satellite networks, many existing models place satellites as independent points on a sphere~\cite{9079921,9218989,9678973,9755277,10969825}. Such models are useful when the main question concerns an aggregate quantity, such as the number of visible satellites or a first-order signal-to-interference-plus-noise ratio (SINR) trend. Their limitation is the removal of orbital-plane information. Consequently, they cannot distinguish satellites on the same orbit from satellites on different orbits, even when their average satellite density is carefully matched.

The missing information is important when the metric depends on how satellites are organized across orbital planes. Examples include whether two neighboring satellites share an orbit, whether a handover crosses between orbits, and whether a route can use neighboring orbital planes. These questions require the association between satellites and orbital planes. They are therefore not defined by an unlabeled Poisson point process (PPP) or binomial point process (BPP).

\begin{figure}
	\centering
	\includegraphics[width=1\linewidth]{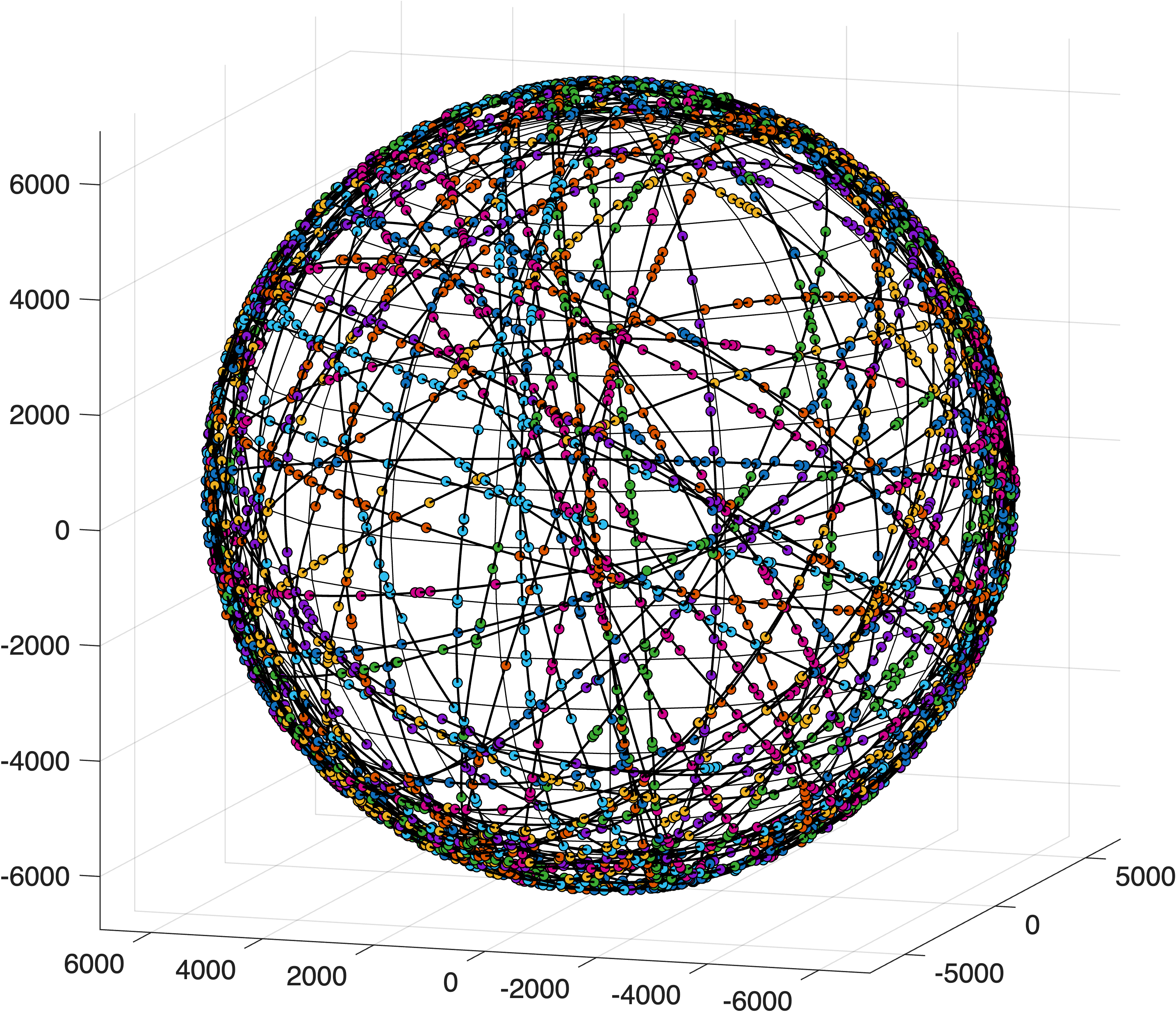}
	\caption{Random orbital support: the Cox model keeps satellites tied to orbital planes while allowing the planes themselves to vary across a heterogeneous deployment.}
	\label{fig:1}
\end{figure}

\begin{figure}
	\centering
	\includegraphics[width=1\linewidth]{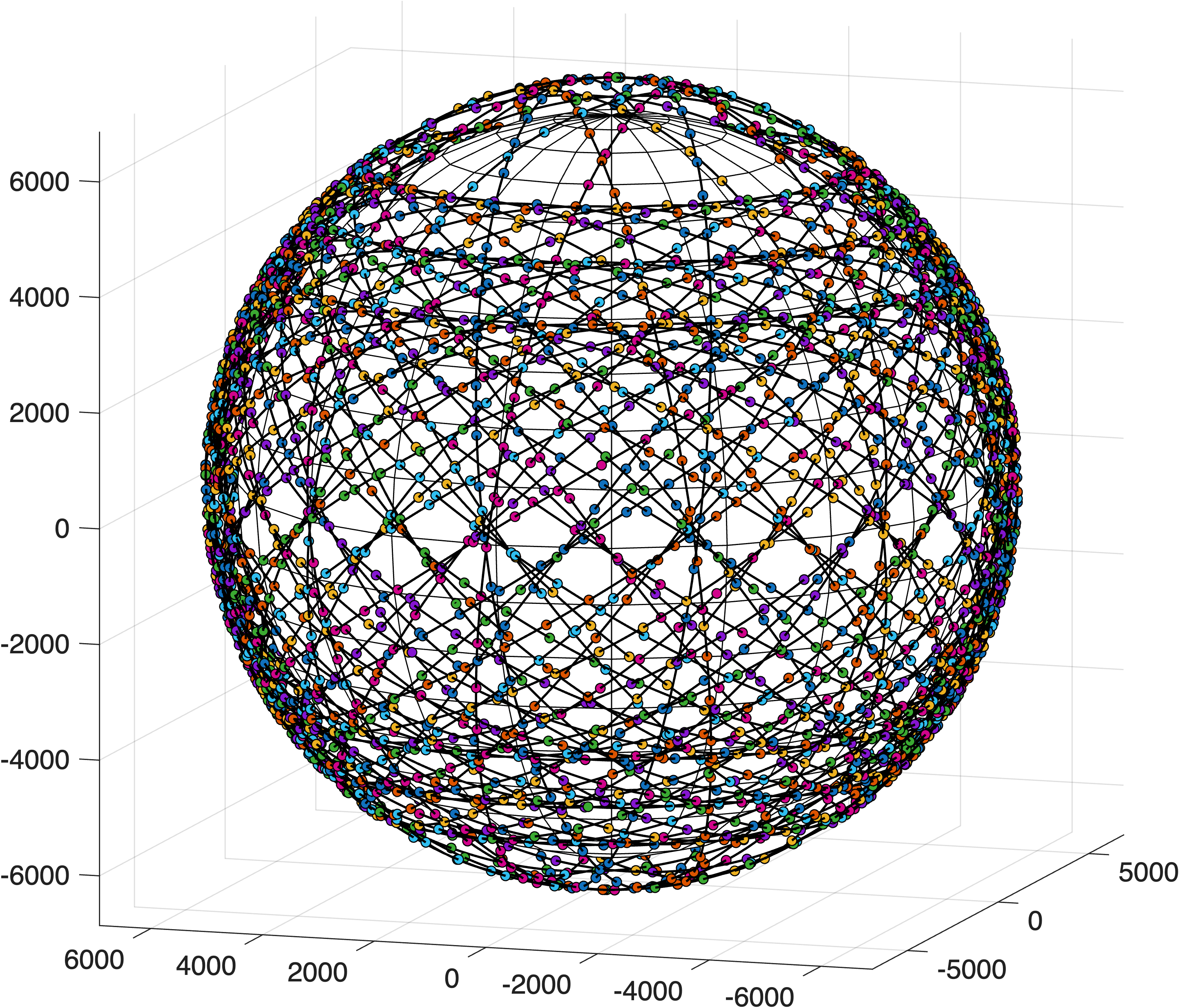}
	\caption{Engineered orbital support: the Walker model preserves the regular shell structure of a designed multi-altitude, multi-inclination constellation.}
	\label{fig:2}
\end{figure}

We develop an orbit-structured modeling framework for LEO and MEO satellite networks. The objective is to select the least detailed model that retains the information required by the metric. The Cox model in Fig.~\ref{fig:1} represents satellites on random orbital support. The Walker model in Fig.~\ref{fig:2} preserves designed orbital planes and satellite phases. We view these models as the random and regular ends of one modeling continuum.

The two component models in this continuum build on prior orbit-aware analyses. Ref.~\cite{10410220} analyzes heterogeneous LEO downlink access and coverage through a superposition of Cox components. Ref.~\cite{10703111} develops the orbit-based Cox construction and its link-level statistics. Ref.~\cite{11159552} develops the Walker point process and relates its time averages to averages over relative phases. The novelty of this article lies in organizing them within a unified model-selection framework rather than in either component construction. We connect them through a hybrid process and evaluate the resulting modeling choices using matched PPP and BPP benchmarks and a propagated Starlink--OneWeb superposition.

Accordingly, we make the following contributions. First, we identify which satellite-network metrics require orbital labels and which can be studied from density alone. Second, we define one parameter that controls the relative number of satellites represented by Walker and Cox components. Third, we measure total, intra-orbit, and inter-orbit handovers under this hybrid model. Finally, we use public orbital data to test whether the models reproduce the latitude dependence of the visible-satellite number. These results turn the modeling continuum into a quantitative selection procedure without replacing known constellation data when they are available.

\section{Why Orbital Geometry Matters}
Satellite networks differ fundamentally from terrestrial networks in that satellite locations and motion are constrained by orbital mechanics. While terrestrial nodes are typically modeled as being distributed over a planar region, satellites are not freely distributed over the surface of a sphere. Instead, they are confined to a collection of orbital planes.

This distinction has important implications for network modeling. Spatially independent models, such as Poisson or binomial models~\cite{9079921,9218989,9678973,9755277,10969825,9313025,9681887}, are not wrong; they are deliberately simplified. They describe where satellites appear on average, but not how they are organized by orbital planes. Real satellites move on orbital trajectories, so satellites on the same plane are constrained by a shared geometric support. This creates spatial dependence that an independent point model cannot represent.

As a result, the spatial configuration of satellites is not determined solely by node density, but also by the distribution of orbital planes over the sphere and the organization of satellites across those planes. In particular, satellites on the same orbital plane tend to cluster along the orbit, whereas satellites from different planes are more widely separated, leading to distinct connectivity patterns and distance characteristics.

A natural question is why orbital planes should be modeled as random when individual constellations are deterministic products of design. The randomness in orbit-structured models is not meant to describe uncertainty within a single engineered constellation. Instead, it captures the aggregate of many independently deployed constellations---whose relative orientations, shell choices, and satellite phasings are only weakly coordinated across operators---as well as ensemble-average performance over families of plausible configurations at the design stage. This interpretation is important: each operator's constellation can remain highly structured internally, but the superposition observed by another network or by a generic user may still have random relative geometry. When a single engineered constellation is the object of study, its regularity is retained explicitly through the Walker model. The framework therefore assigns randomness and regularity each to the regime where it belongs, instead of claiming that all satellite deployments are random.

A useful way to read this distinction is to separate \emph{where randomness enters} from \emph{what structure is preserved}. A spatially independent model introduces randomness directly at the satellite-location level and then averages away the orbital labels. An orbit-structured model introduces randomness, if needed, at the orbital-support level and then keeps the satellites tied to that support. This difference is small for aggregate density calculations, but it is decisive for any question involving same-plane and cross-plane interactions. The purpose of the model is therefore not only to reproduce the distribution of visible satellites, but also to preserve the relational information among them.

The distinction is exact for orbit-dependent metrics. A PPP or BPP retains no orbital-plane identity. It can still answer questions that depend only on instantaneous locations. It cannot define an intra-orbit or inter-orbit event unless artificial labels are added. Such labels would not restore the geometric dependence created by common orbital support.

This motivates the use of stochastic geometry models that explicitly incorporate orbital structure. In this paper, satellite configurations are constructed from orbital planes and the satellites supported on them, rather than being modeled as independent points on the sphere. Thus, randomness is used only where it is meaningful: to describe unknown, heterogeneous, or aggregate orbital geometry, not to replace the deterministic design of a known constellation. In this sense, the Cox and Walker models are best viewed as complementary abstractions, not as mutually exclusive claims about reality.

\section{Cox Model: Random Orbital Support}\label{S:2}
The Cox model represents one end of the modeling continuum, where randomness is introduced at the level of orbital planes. It is useful when the analyst wants to keep orbital planes in the model while still allowing randomness across the deployment. Instead of scattering satellites directly over the sphere, the model first creates orbital planes and then places satellites on those planes. The orbital plane is therefore the basic geometric object, and the satellites inherit its structure.

This two-level construction is the key idea. First, orbital planes are generated as random geometric support. Second, satellites are placed along the generated planes. Thus, the randomness is not an arbitrary placement of satellites in space; it is randomness in the orbital support on which satellites are allowed to lie. This naturally leads to an orbit-based Cox point process~\cite{10410220,10703111}.

In the simplest isotropic version, the model is controlled by two intuitive parameters: the average number of orbital planes and the average number of satellites per plane. Increasing the first parameter creates more orbital planes, while increasing the second places more satellites on each plane. This distinction is important because two networks with the same total number of satellites can exhibit substantially different spatial behavior depending on whether the satellites are spread across many planes or concentrated on fewer planes.

This two-stage conditional structure is particularly well suited to modern satellite networks with heterogeneous or uncoordinated orbital deployments. With decreasing launch costs, current plans indicate that a large number of satellites will be deployed individually by many network operators to best serve their users. The overall orbital configuration will thus be a superposition of various orbit structures. The Cox model should be interpreted at this aggregate level: it does not assert that each operator randomly throws satellites into space, but rather abstracts the relative geometry among independently designed shells whose mutual alignment is not centrally optimized. Variability at this level is precisely what the random conditional structure captures.

A useful feature of the isotropic Cox model is that it restores a form of statistical symmetry. Instead of analyzing every possible user location separately, one can study a representative user while still retaining the fact that satellites live on orbital planes. This makes the model analytically useful without erasing the orbital structure~\cite{10703111}.

More detailed distributions of altitude, inclination, plane orientation, and satellite phase can replace the isotropic assumptions when such information is available. Section~VI uses an empirical orbit-aware representation for the Starlink--OneWeb comparison. The Cox model remains an abstraction. It does not replace a complete ephemeris, and it does not enforce station keeping or minimum separation unless these conditions are added.

This interpretation also explains why the Cox model should not be judged only by whether it reproduces a known Walker-like shell. If a complete ephemeris is available and the objective is to predict that particular system, the deterministic description should be used. The Cox model is more valuable when the analyst asks a different question: what performance behavior emerges from random orbital support, uncertain future deployments, or the superposition of many independently designed shells? In such cases, the random-orbit abstraction provides a tractable way to study orbital dependence without committing to one specific constellation snapshot.

\begin{remark}
	The Cox model is not always simpler than a Poisson or binomial model. Its advantage is different: it retains the orbital planes as part of the model, so quantities involving visible arcs, interference regions along an orbit, handover paths, and inter-orbit relationships can be described directly. The resulting expressions may require additional integration over orbital planes, but they preserve the geometry that independent point models remove.

Another advantage of orbit-structured modeling is that motion can be attached to the orbits themselves. This is important for handover and routing, where the relevant question is not only where satellites are at one instant, but how their relative geometry evolves over time.
\end{remark}

\section{Walker Model: Engineered Orbital Support}
The Walker model represents the opposite end of the modeling continuum, where orbital planes, inclinations, altitudes, and satellite phases are prescribed by design. It is therefore appropriate when the target is a known engineered constellation rather than an aggregate of many loosely coordinated deployments.

Real constellation shells are often designed for a clear mission. Broadband systems may emphasize lower inclinations and dense service regions, while sensing or global-coverage systems may use higher inclinations. In either case, the planes and satellites are not arbitrary; they are arranged to satisfy coverage, capacity, launch, and operational constraints.

The Walker point process preserves this engineered regularity~\cite{11159552}. Its inputs are the number of planes, the number of satellites per plane, the altitude, the inclination, and the phase pattern. These quantities define the initial constellation, and the subsequent motion follows from the orbital evolution. Thus, the model captures a particular shell or a family of designed shells without replacing their regular structure by randomness.

An important discussion point is that the Walker model preserves the engineering intent of the constellation. The model does not replace the shell design by randomness; it keeps the planned inclinations, altitudes, plane spacings, and satellite phasing. Randomness may still enter through the initial relative phase used for averaging, but the underlying relative geometry remains regular. This is why the Walker model is the natural counterpart to the Cox model: one describes uncertain orbital support, while the other describes designed orbital support.

Orbital motion and Earth rotation change the relative phase between a user and the constellation. If the relevant angular-speed ratios are rational, this relative state repeats. Otherwise, the state explores the phase space without exact repetition. In both cases, representative phase states can replace a prohibitively long time simulation for long-term averages~\cite{11159552}. Fig.~\ref{fig:5} illustrates this relation for routing availability.

For instance, the coverage time fraction---the fraction of time that a user is covered by at least one satellite over a long horizon---would ordinarily require long system-level simulations. Under the Walker view, such long-term quantities can often be evaluated by averaging over representative spatial distributions~\cite{11159552}. The same idea is useful for routing paths or nearest-distance graphs, where system-level simulation over a long time horizon becomes costly as the number of satellites and orbital planes increases.

A practical multi-operator satellite network may contain several engineered shells. Each shell with known orbital planes and satellite phasing retains its Walker structure. The uncertainty lies in the relative geometry among independently operated shells rather than in the internal structure of each shell. Their relative orientations and phases can therefore be modeled as random. Satellite populations whose orbital support is known only statistically are represented by a Cox component. The superposition of these Walker and Cox components leads naturally to the hybrid model in Section~V.

\section{Choosing the Right Satellite Spatial Model}
Once orbital planes are kept in the model, new network questions become visible. We can ask whether two neighboring satellites are on the same plane, whether a handover crosses between planes, or whether an inter-satellite route can bridge neighboring orbital planes. These are natural questions, but they are not well-defined in a model that contains only unlabeled points on a sphere.

We select among the models by asking which information the metric of interest needs. A PPP or BPP is sufficient when density and instantaneous locations determine the metric. A Cox model is appropriate when orbital support matters but its exact distribution is uncertain. A Walker model is appropriate when a known design and its phases matter. Table~\ref{tab:modelguide} extends this model-selection guide with the required inputs, computational cost, and analytical tractability.

We formalize a partially known or multi-operator deployment as follows. Let $N_{\rm W}$ be the deterministic number of satellites represented by Walker components. Let $\bar N_{\rm C}$ be the mean number represented by the Cox component. The hybrid satellite process at time $t$ and the Walker satellite fraction are
\begin{equation}
\Phi_{\eta}(t)=\Phi_{\rm W}^{(N_{\rm W})}(t)\cup
\Phi_{\rm C}^{(\bar N_{\rm C})}(t),\qquad
\eta=\frac{N_{\rm W}}{N_{\rm W}+\bar N_{\rm C}}.
\label{eq:hybrid}
\end{equation}
Here, $\Phi_{\rm W}^{(N_{\rm W})}(t)$ is the union of the retained Walker components. The process $\Phi_{\rm C}^{(\bar N_{\rm C})}(t)$ represents random orbital support. The value $\eta=0$ gives a Cox-only model and $\eta=1$ gives a Walker-only model. We use the mean Cox satellite number because its realized number is random.

Equation~\eqref{eq:hybrid} does not assert that the superposition of deterministic Walker constellations is itself a Cox process. Known operator shells remain Walker components. Random relative orientations and phases can be assigned to these components when they are not coordinated. The Cox component is reserved for orbital support that is uncertain or represented statistically. This distinction makes the hybrid model usable with partial operator information.

The construction also gives a direct calibration procedure. We place every satellite with known shell geometry and phase in the Walker component. We fit the altitude, inclination, plane-orientation, and along-orbit distributions of the remaining population to the Cox component. Equation~\eqref{eq:hybrid} then determines $\eta$ from the known satellite number and the fitted mean residual number. If a shell design is known but its relative orientation or phase is unavailable, we keep the shell as a Walker component and randomize only those relative quantities.

\begin{table*}[t]
	\centering
\caption{Practical Guide to Satellite Spatial Models}
	\label{tab:modelguide}
	\scriptsize
	\renewcommand{\arraystretch}{1.12}
	\setlength{\tabcolsep}{3pt}
	\begin{tabular}{@{}p{0.095\textwidth}p{0.185\textwidth}p{0.145\textwidth}p{0.14\textwidth}p{0.17\textwidth}p{0.18\textwidth}@{}}
		\toprule
		\textbf{Model} & \textbf{Information preserved} & \textbf{Required input} & \textbf{Typical realization cost} & \textbf{Analytical tractability} & \textbf{Recommended use} \\
		\midrule
		Poisson or binomial &
		Density and instantaneous locations. No orbital labels. &
		Mean or fixed satellite number and altitude law. &
		$O(N)$ per snapshot. &
		High for aggregate snapshot metrics. &
		Visibility, first-order coverage trends, and baselines. \\
		\midrule
		Cox orbital model &
		Random orbital support and orbital labels. &
		Plane and along-orbit intensity distributions. &
		$O(L+N)$ per realization. &
		Conditional analysis is tractable. Plane averaging adds cost. &
		Uncertain deployments and orbit-dependent metrics. \\
		\midrule
		Walker model &
		Designed planes, phases, and motion. &
		Shell geometry and phase pattern. &
		$O(TN)$ for $T$ time samples. &
		Phase averaging can replace long time averages. &
		Known constellations, mobility, and routing. \\
		\midrule
		Hybrid model &
		Known Walker components and random orbital support. &
		Known shells, Cox distributions, and $\eta$. &
		$O(L+TN)$. &
		Model-dependent. Conditioning separates the components. &
		Partially known multi-shell or multi-operator networks. \\
		\bottomrule
	\end{tabular}
\end{table*}
The costs in Table~\ref{tab:modelguide} describe geometry generation or propagation for $N$ satellites, $L$ random planes, and $T$ time samples. They exclude metric-specific processing. For example, constructing a routing graph also requires neighbor searches and connectivity tests. Analytical tractability similarly depends on the metric. The table therefore compares the spatial models rather than claiming one universal end-to-end complexity.

This guide also helps interpret apparent agreement among models. Agreement in an aggregate metric, such as a broad SINR coverage trend, should not be read as proof that orbital structure is irrelevant. It means that the chosen metric is less sensitive to the information that was removed. Conversely, if the metric asks about handover type, orbital-plane membership, or routing through neighboring planes, then a spatially independent model is missing the objects needed to define the question.

In this setting, the Cox model captures randomness in orbital support, whereas the Walker model captures regularity in orbital deployment. The distinction is important not only in terms of spatial structure but also in how temporal behavior is characterized. In the Cox model, satellite motion is attached to random orbital trajectories. In the Walker model, motion follows a designed repeating structure, so long-term behavior can be studied through relative spatial averaging.

In practice, the choice between the two models follows from the deployment and the analysis goal. The Walker model is appropriate when a single engineered constellation with known parameters is analyzed, especially for handover, routing, coverage time fraction, and other time-domain questions where the exact phasing and periodicity matter. The Cox model is preferable for aggregates of independently deployed constellations, for design-stage analysis where the configuration is not yet fixed, and for geometry-dependent metrics where conditioning on random orbital support gives analytic leverage. For broad SINR coverage trends alone, a simpler Poisson or binomial model may already be adequate as a first-order approximation; the added value of orbit-structured models is significant when the metric refers to orbital planes, inter-plane transitions, handover, or multi-hop connectivity. In mature multi-operator systems, each known operator shell remains a Walker component, while a Cox component represents satellite populations whose orbital support is known only statistically.

\section{Orbit-Aware Insights}
We next examine an aggregate metric, a mobility metric, and a routing metric. We use a spherical Earth of radius 6371~km and rotate it once per sidereal day.

\subsection{Insight 1: Orbital Support Captures Latitude Dependence}
\begin{figure}
	\centering
	\includegraphics[width=1\linewidth]{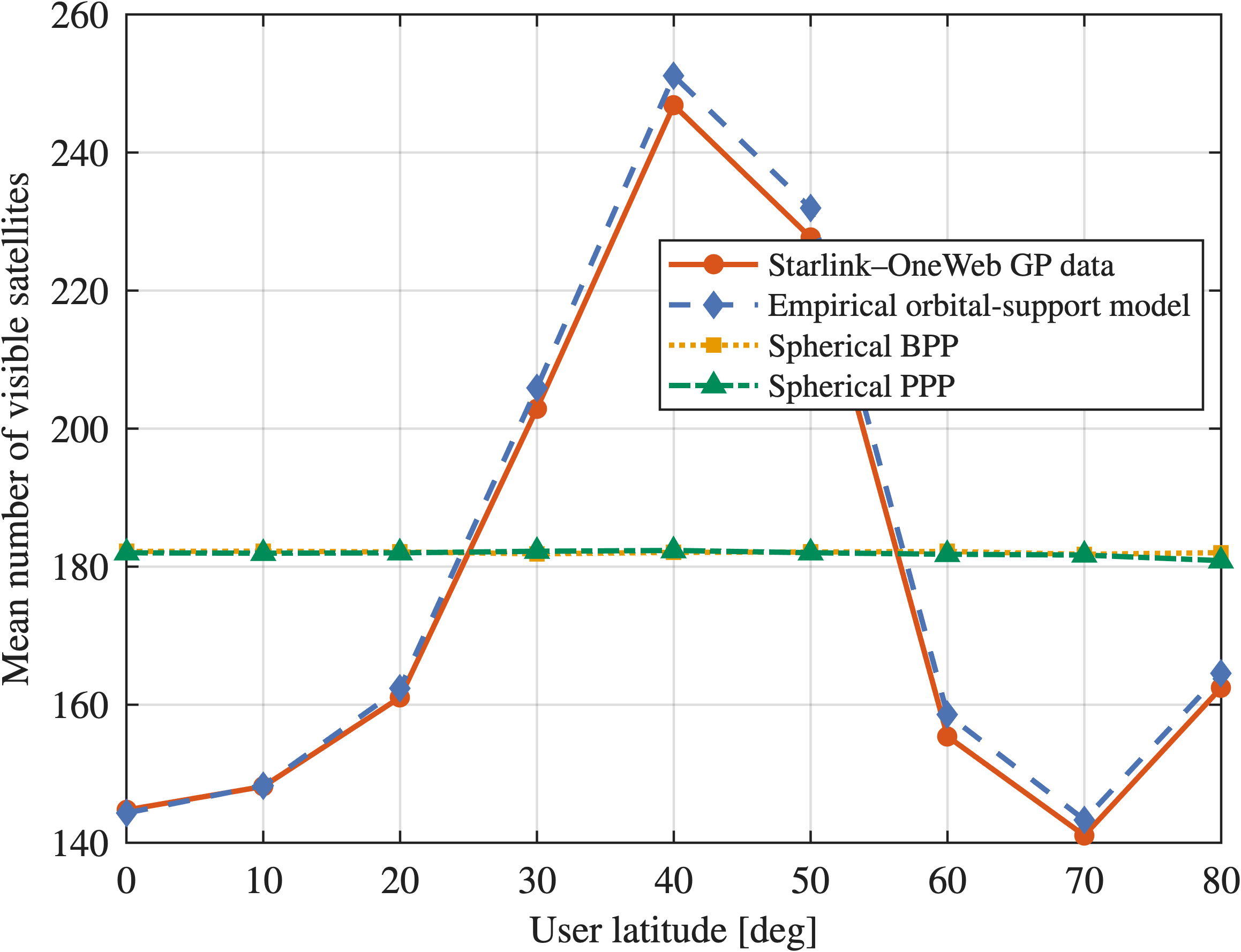}
	\caption{Mean visible-satellite number versus user latitude in an information-removal comparison. The reference superposes propagated Starlink and OneWeb public orbital data. The empirical orbit-aware representation retains the orbital support of each record while randomizing its along-orbit phase. The BPP and PPP additionally remove the orbital-plane information while matching the satellite population and empirical altitude distribution.}
	\label{fig:3}
\end{figure}

The public-data reference consists of Starlink and OneWeb orbit mean-elements message (OMM) files downloaded from CelesTrak on September 6, 2026~\cite{CelesTrakGP}. A reproducible mean-motion limit of 16 revolutions per day supports a common 24-hour SGP4 interval. This procedure retains 11,058 Starlink and 651 OneWeb records. Their superposition is propagated from 00:00 UTC on September 6, 2026, at 600-second intervals. The evaluation covers user latitudes from $0^\circ$ to $80^\circ$ in $10^\circ$ increments and 12 equally spaced longitudes. A satellite is visible above a $10^\circ$ minimum elevation angle.

The empirical orbit-aware representation is constructed from the same 11,709 retained records. For each record, it preserves the inclination and right ascension of the ascending node. It also maps the recorded mean motion to a circular-orbit radius. The along-orbit phase is sampled independently and uniformly over $[0,2\pi)$ in each of 200 realizations. The representation therefore removes the exact satellite phases and detailed orbital dynamics while preserving the observed orbital support. It does not impose Walker plane spacing or satellite phasing. It does not generate orbital support from a Cox random-plane distribution. It also does not divide the satellites into the $\eta$-controlled Walker and Cox components of the hybrid model in Section~V. Thus, it is an empirical orbit-aware representation rather than a Walker, Cox, or hybrid model.

The BPP places exactly 11,709 points independently and uniformly in direction while retaining the same set of circular-orbit radii. The PPP uses a Poisson satellite number with mean 11,709 and samples each radius from the same empirical distribution. Both baselines apply the same visibility rule. Neither baseline retains the recorded inclinations, orbital-plane orientations, or orbit labels.

Fig.~\ref{fig:3} shows that the propagated Starlink--OneWeb superposition varies strongly with latitude. The empirical orbit-aware representation reproduces the mean visible-satellite number with a mean absolute percentage error of 1.25\%. The BPP and PPP errors are 19.64\% and 19.45\%, respectively. For the mean nearest-visible-satellite distance, the corresponding errors are 1.98\%, 4.29\%, and 4.22\%.

The comparison is therefore an information-removal experiment. The small error after randomizing the along-orbit phases shows that the observed orbital support carries most of the latitude dependence for this aggregate metric. The much larger errors after removing the orbital planes show that matching the satellite population and altitude distribution is not sufficient. The result does not validate a particular Walker, Cox, or hybrid construction. It establishes the more fundamental conclusion that preserving orbital-support information produces a measurable quantitative improvement when reproducing the latitude dependence of an operational satellite network.

\subsection{Insight 2: Partial Regularity Changes Handover Type}
\begin{figure}
	\centering
	\includegraphics[width=1\linewidth]{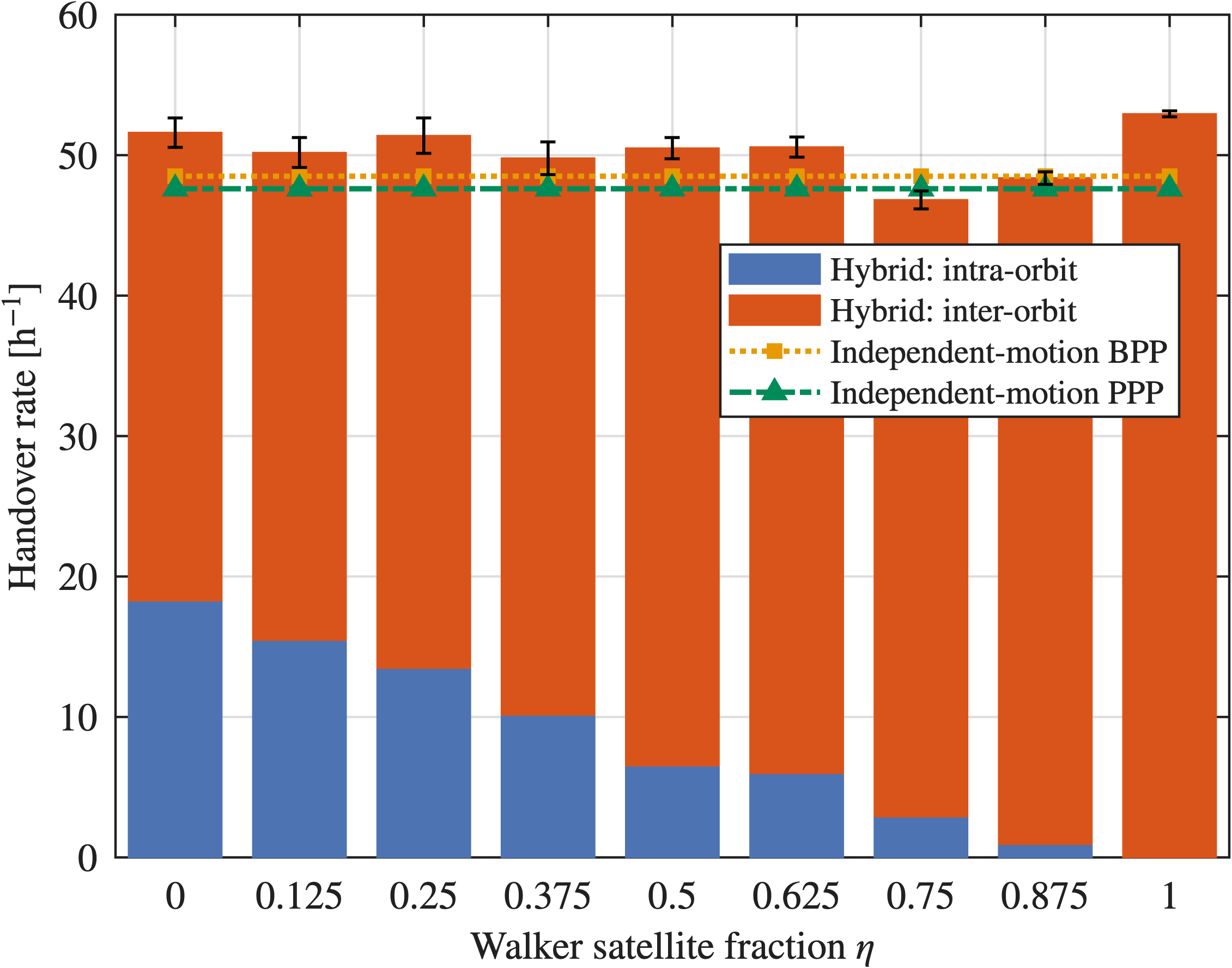}
	\caption{Handover rate versus the Walker satellite fraction $\eta$. The hybrid rate is separated into intra-orbit and inter-orbit events. The independently moving BPP and PPP provide total-handover baselines with the same mean satellite number and angular-speed scale. Error bars show one standard error for the hybrid total.}
	\label{fig:4}
\end{figure}

For Fig.~\ref{fig:4}, we use $\eta=0,0.125,\ldots,1$. The Walker component contains $40\eta$ equally spaced planes with 30 equally spaced satellites per plane. Its Walker phase parameter is one. The Cox component has a Poisson plane number with mean $40(1-\eta)$ and a Poisson satellite number with mean 30 per plane. Both components use 550-km circular orbits. The Walker inclination is $53^\circ$. The Cox plane orientations are isotropic, and its along-orbit phases are uniform. The mean satellite number is 1,200 for every $\eta$. We observe a user at $30^\circ$ latitude and $0^\circ$ longitude for one hour with a 10-second step and a $10^\circ$ minimum elevation angle. We count a handover when the nearest visible satellite changes. With common transmit power and distance-dependent path loss, this association principle maximizes the instantaneous received power. Each point uses the same circular-orbit angular-speed scale. We average 100 independent realizations for each $\eta$.

For a dynamic comparison, we assign every BPP and PPP point an independent isotropic direction of motion. Although this independent isotropic motion model has not been established in the literature, it preserves the BPP or PPP distribution at each time. This benchmark adds independent motion marks to the PPP and BPP. Because these models retain no orbital-plane identity, they provide only the total handover rate and cannot separate intra-orbit from inter-orbit handovers.

The BPP and PPP produce 48.50 and 47.61 total handovers per hour. The hybrid total remains between 46.82 and 52.94 over $\eta$. The decomposition changes substantially. The mean intra-orbit rate decreases from 18.28 at $\eta=0$ to zero at $\eta=1$, while the inter-orbit rate increases from 33.34 to 52.94. The zero endpoint follows from the phase pattern used in this Walker example and is not a universal property of Walker constellations. Thus, a density-matched independent model can approximate the total rate in this setting but cannot determine which orbital relationships produce it.

\subsection{Insight 3: Routing Depends on Inter-Plane Geometry}
\begin{figure}
	\centering
	\includegraphics[width=1\linewidth]{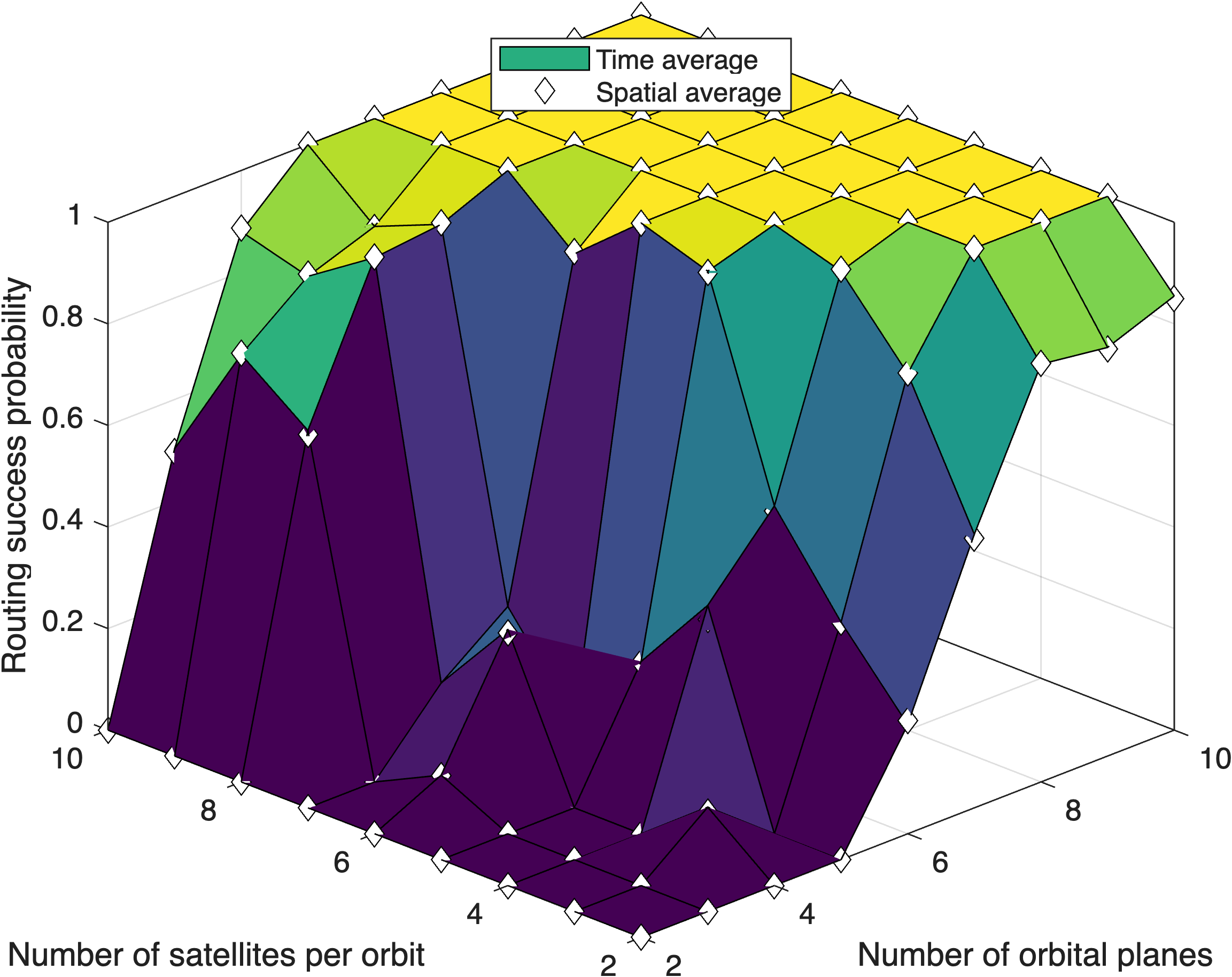}
	\caption{Orbit-aware routing: multi-hop connectivity depends on both satellite density and the ability to bridge neighboring orbital planes.}
	\label{fig:5}
\end{figure}

The routing success probability is the probability that at least one multi-hop path connects two fixed ground users, where the route is the minimum-hop path. The Walker shell is at 550~km with a $43^\circ$ inclination. We vary the numbers of planes and satellites per plane independently from 2 to 10. The users are at $30^\circ$ latitude and are separated by $180^\circ$ in longitude. This separation is a long-haul stress case. It is not intended to represent every traffic pair.

Each user connects to every satellite above its local horizon. Intra-plane links connect each satellite to its preceding and following satellites on the same plane. Through inter-plane links, a satellite also connects to the two nearest line-of-sight satellites on the two adjacent planes. Selecting these cross-plane neighbors minimizes their distances among the eligible adjacent-plane links. Every inter-satellite link satisfies geometric line of sight. At 550~km, this condition imposes a maximum chord distance of 5,408~km. We do not impose a shorter hardware range and do not model acquisition delay or pointing error. The result is therefore an upper bound for this neighbor policy.

The surface in Fig.~\ref{fig:5} averages one initial geometry over 100,000~seconds with a 10.2345-second step. The markers average 10,000 independent initial phases and plane rotations at one time. Their agreement shows that phase sampling reproduces the long-term routing probability for this Walker model. The conclusion concerns the equivalence of these two averages under the stated geometry. It does not claim that the restricted neighbor policy is an optimized operational routing protocol.

From the perspective of network design and planning, this equivalence is particularly valuable. Time averaging over long horizons is computationally expensive, especially when combined with Monte Carlo sampling. In contrast, geometric averaging directly captures the same performance through a spatial average over independent realizations at a fixed time, significantly reducing simulation complexity. The close match in Fig.~\ref{fig:5} confirms that geometric sampling provides an efficient and accurate alternative to long-horizon system-level simulation for evaluating large-scale satellite networks.

\begin{remark}
These results show that once orbital planes are incorporated into the model, the relevant performance metrics extend beyond conventional point-based quantities. Same-orbit nearest-neighbor probability and inter-orbit handover fraction require orbital labels, while the routing success probability in Fig.~\ref{fig:5} requires the stated orbit-indexed neighbor policy. An unlabeled BPP or PPP cannot define these quantities without additional orbital or connectivity marks. The routing result also illustrates a practical benefit of the Walker view: long-term behavior can be evaluated through spatial averaging over representative geometric configurations rather than through long time-domain simulations.
\end{remark}

\section{Conclusion}
A satellite spatial model must retain the information required by its target metric. A PPP or BPP can describe aggregate instantaneous quantities that depend on spatial layout at a given time. A Cox model preserves random orbital support, while a Walker model preserves a known design. Their hybrid superposition represents partial knowledge through the Walker satellite fraction $\eta$.

The Starlink--OneWeb comparison shows that this distinction is quantitative. The empirical orbit-aware representation reproduces the latitude-dependent visible-satellite number much more accurately than matched spatially independent baselines. The handover comparison reaches a complementary conclusion. The total handover rates can be similar, yet only the hybrid model separates intra-orbit and inter-orbit events.

More broadly, the proposed framework highlights that modern satellite networks can be viewed as a continuum between randomness and regularity, represented by the Cox and Walker models, respectively. As emerging multi-operator and multi-shell deployments exhibit hybrid characteristics, combining these models provides a flexible approach to capturing realistic network geometries. This hybrid viewpoint is especially important for future non-terrestrial networks, where the user may observe not one isolated constellation but a collection of shells operated by different entities and individually optimized for different services.

The broader lesson is that stochastic geometry for satellite networks should evolve from density-only modeling toward structure-aware modeling. The next step is to develop models that can retain orbital labels, shell identities, mobility, and service-region geometry while remaining simple enough for system-level insight. Understanding how orbital geometry enables new forms of spatial and temporal analysis, beyond the scope of spatially independent models, remains an important direction for future research.

The present validation covers one public-data snapshot and idealized link rules. Long-term calibration should use successive orbital-element snapshots to capture differential precession, drag, maneuvers, and station keeping. For Cox and hybrid models, these snapshots can update the distributions of altitude, inclination, plane orientation, and satellite phase as the deployment evolves. Operator-dependent activity, frequency reuse, and scheduling should enter as operational marks. These extensions can improve fidelity without removing the orbital support needed by the metric.

\vspace{0.5em}
\section*{Acknowledgment}
This work was funded by NRF RS-2024-00334240 and by NRF RS-2023-00247682.

\vspace{0.5em}

\bibliographystyle{IEEEtran}
\bibliography{ref_v12}
\begin{IEEEbiographynophoto}{Chang-Sik Choi}
Chang-Sik Choi received the B.S. degree (summa cum laude) in electrical engineering from Seoul National University, and the M.S. and Ph.D. degrees in electrical engineering from the University of Texas at Austin. He received the Kwanjeong International Scholarship (2012--2017) and the National Science and Technology Scholarship. He held internships at Apple Inc., Samsung Research America, and M87. He was a Senior System Engineer at Qualcomm Wireless R\&D and is currently an Assistant Professor at the Korea Advanced Institute of Science and Technology, Daejeon, South Korea. His research topics include cellular networks, vehicular networks, satellite communications, and communications for autonomous driving.
\end{IEEEbiographynophoto}

\end{document}